\documentclass[12pt]{article}
\usepackage{longtable,supertabular}
\usepackage{amsmath}
\usepackage{amssymb}
\usepackage{latexsym}
\usepackage{a4wide,color}
\usepackage{multirow}
\usepackage{ntheorem}
\usepackage[square,numbers,sort]{natbib}
\usepackage[title]{appendix}
\usepackage{array}
\usepackage{makecell}

\newcommand{\F}{\mathbb{F}}

\title{\bf Infinitely Many New Families of BCH Codes With Determined Minimum Distances}

\author{Ziyan Xie, Hao Chen, Yaqi Chen, Xiwang Cao and Gaojun Luo
\thanks{Ziyan Xie, Xiwang Cao and Gaojun Luo are with the School of Mathematics, Nanjing University of Aeronautics and Astronautics, Nanjing 211106, China (e-mail: xieziyan@nuaa.edu.cn, xwcao@nuaa.edu.cn, gaojun\_luo@nuaa.edu.cn).
Xiwang Cao and Gaojun Luo are also with the Key Laboratory of Mathematical Modelling and High Performance Computing of Air Vehicles (MIIT), Nanjing 211106, China.	
Hao Chen is with the School of Mathematics, Jinan University, Guangzhou 510632, China (e-mail: haochen@jnu.edu.cn). Yaqi Chen is with the College of Cyber Security,  Jinan University, Guangzhou 510632, China (e-mail: chenyq@stu.jnu.edu.cn).
The work of Hao Chen, Xiwang Cao, and Gaojun Luo was supported by the National Natural Science Foundation of China under Grants 62032009, 12571575 and 12401690, respectively (Corresponding author: Hao Chen).}}

\begin{document}
	
	\maketitle
	\begin{abstract}
		  The minimum distances of BCH codes are larger than or equal to their designed distances. However, it is difficult to determine the true minimum distances of BCH codes. After many works, for special lengths and designed distances, exact minimum distances of BCH codes have been proved equal to their designed distances. For example, a classical result due to Farr asserts that the binary BCH code of length $n=2^m-1$ and designed distance $2t+1$ has its minimum distance $2t+1$, if $$\sum_{i=0}^{t+1} \displaystyle{2^m-1 \choose i} >2^{mt},$$ or $$m>\log_2(t+1)!+1.$$\\

In this paper, we give two general results on sufficient conditions such that the true minimum distances of BCH codes equal to their designed minimum distances. Based on these two results, infinitely many new families of BCH codes with true minimum distances equal to their designed minimum distances are given.\\

 \end{abstract}

\section{Introduction}

\subsection{Preliminaries}

Let $q$ be a prime power and ${\F}_q$ be the finite field with $q$ elements. Let ${\F}_{q^m}$ be the extension field of ${\F}_q$. Then the trace function is defined by $$Tr: {\F}_{q^m} \longrightarrow {\F}_q,$$ $$Tr(x)=x+x^q+\cdots+x^{q^{m-1}}.$$ It is clear that $Tr$ is a ${\F}_q$-linear mapping. The norm function is defined by $$N: {\F}_{q^m}^{*} \longrightarrow {\F}_q^{*},$$ $$N(x)=x\cdot x^q \cdots x^{q^{m-1}}.$$ The norm function is a morphism between two multiplicative groups.\\

Let ${\F}_q^n$ be the $n$-dimensional linear space over ${\F}_q$ endowed with the Hamming metric. The support of a vector ${\bf a}=(a_0,\ldots,a_{n-1})\in {\F}_q^n$ is $$supp({\bf a})=\{i: a_i \neq 0\}.$$ The Hamming weight $wt({\bf a})$ of a vector ${\bf a} \in {\F}_q^n$ is the cardinality of its support. The distance $d({\bf a}, {\bf b})$ between two vectors ${\bf a}$ and ${\bf b}$ is $d({\bf a}, {\bf b})=wt({\bf a}-{\bf b})$. \\

 Let ${\bf C} \subseteq {\F}_q^n$ be a $q$-ary code. Its minimum distance is $$d({\bf C})=\min_{{\bf a} \neq {\bf b}} \{d({\bf a}, {\bf b}):  {\bf a} \in {\bf C}, {\bf b} \in {\bf C} \}.$$  A linear $[n,k,d]_q$ code in ${\F}_q^n$ is a linear subspace ${\bf C}$ of dimension $k$ in ${\F}_q^n$, with  minimum distance $d$. It is obvious that the minimum distance of a linear code is the minimum weight of nonzero codewords of this linear code.  The target of the theory of error-correcting codes is to construct linear codes with large $k$ and $d$ when $n$ is given.  In this paper, we call a linear $[n,k,d]_q$ code optimal if there is no linear $[n,k,d+1]_q$ code. A linear $[n,k,d]_q$ code is called almost optimal if there is no linear $[n,k,d+2]_q$ code. For the Singleton bound and the Griesmer bound, see \cite{HP,MScode}. \\

\subsection{Cyclic codes and BCH codes}

BCH codes are one of the most important classes of linear codes, due to their fast encoding and decoding. We recall some basic facts about cyclic codes, negacyclic codes and the BCH bound.\\

A linear code ${\bf C}\subseteq{\F}_q^n$ is called cyclic if
$(c_{n-1},c_0,\ldots,c_{n-2})\in {\bf C}$ whenever
$(c_0,c_1,\ldots,c_{n-1})$ $\in {\bf C}$. The dual code of a cyclic code is a cyclic code. A codeword ${\bf c}$ in a cyclic code is identified with a polynomial ${\bf c}(x)=c_0+c_1x+\cdots+c_{n-1}x^{n-1}\in {\F}_q[x]/(x^n-1)$.
Every cyclic code is a principal ideal in the ring ${\F}_q[x]/(x^n-1)$ and is generated by a
factor $g(x)$ of $x^n-1$. The polynomial $h(x)=\frac{x^n-1}{g(x)}$ is the parity-check polynomial of this cyclic code. Let $n$ be a positive integer satisfying $\gcd(n,q)=1$, and ${\mathbb Z}_n={\mathbb Z}/n{\mathbb Z}=\{0, 1, \ldots, n-1\}$ be the set of residue classes modulo $n$.
A subset $C_{i,q}$ of ${\mathbb Z}_n$ is called a cyclotomic coset
if $$C_{i,q}=\{i, qi, \ldots, q^{l-1}i\}\pmod n,$$ where $i \in {\mathbb Z}_n$ is fixed and $l$ is the smallest
positive integer such that $q^l \cdot i \equiv i \pmod n$. It is clear that cyclotomic cosets correspond
to irreducible factors of $x^n-1$ in ${\F}_q[x]$. Therefore, the generator polynomial of a cyclic code of length $n$ over $\F_q$ is the product of several irreducible factors of $x^n-1$.
The defining set $T$ of a cyclic code with generator polynomial $g(x)$ with respect to a primitive $n$-th root of unity
$\beta$ in an extension field of ${\F}_q$ is the following set
$${\bf T}=\{i: g(\beta^i)=0\}.$$ Then the defining set of a cyclic code is the disjoint union of several cyclotomic cosets.\\

BCH codes and the BCH bound were introduced in \cite{BC,Hoc}. The BCH (Bose-Chaudhuri-Hocquenghem) bound asserts that the minimum distance of a cyclic code is at least $\delta$ if there are $\delta-1$ consecutive elements in its defining set, see \cite{MScode,HP}. Actually, many lower bounds on minimum distances of cyclic codes, including the Hartmann-Tzeng bound, the Roos bound, see \cite{MScode,HP}, and Weil-Serre type bounds in \cite{Ferruh} have been obtained. It is also interesting to determine the exact covering radius of certain cyclic codes, see \cite{MC,SH}.\\

Let $n$ be a positive integer satisfying $\gcd(n,q)=1$. Let $\alpha$ be a primitive $n$-th root of unity. Then $\alpha$ is in an extension field of ${\F}_q$. Let $m_{b+i}(x) \in {\F}_q[x]$ be the minimal polynomial of $\alpha^{b+i}$. Let $M_{b,\delta}(x)$ be the least common multiple of $m_b(x), m_{b+1}(x), \ldots, m_{b+\delta-2}(x)$. The cyclic code generated by $M_{b,\delta}(x)$ is the BCH code, which is denoted by ${\bf C}_{(q,n,\delta,b)}$.  When $n=q^m-1$, the BCH code is called primitive. If $b=1$, the BCH code is called narrow-sense. BCH codes have been studied for many years, and the dimensions and the minimum distances of many infinite families of BCH codes were determined, see \cite{Ding,Miao,MScode}. Many BCH codes are optimal or best known codes, see \cite{MScode,Charpin,Ding1,Ding,Miao}.\\

\subsection{Previous known results}
It is a long-standing difficult problem to determine the exact minimum distances of BCH codes and cyclic codes. We refer to two nice surveys \cite{Charpin,Ding} and Chapter 9 of the book \cite{MScode}. We summarize previous results on exact minimum distances of BCH codes as follows.\\

\begin{enumerate}
	\item The code $C_{(2,n,a,1)}$ has minimum distance $d=a$ if $n=ab$, see \cite[Page 259]{MScode};
	
	\item The code $C_{(2,2^{m}-1,\delta,1)}$ has $d=\delta$ if
	\begin{itemize}
		\item $\delta=2^{m-1}-2^{i}-1$, where $\frac{m}{2}-1 \le i$, see \cite{E. R. Berlekamp};
		\item $\delta=2^{m-1-s}-2^{m-1-s-i}-1$, where $1\le i\le m-s-2$ and $0\le s\le m-2i$, see \cite{T. Kasami and S. Lin};
		\item $\delta=2t+1$ and either $\sum_{i=0}^{t+1}\binom{2^{m}-1}{i}>2^{mt}$ or $m>\log_{2}(t+1)!+1$, see \cite[Page 259]{MScode};
		\item $\delta=9$, $8 \mid m$ and $m \geq 8$, see \cite{Chen2};
		\item $\delta=15$, $14 \mid m$ and $m \geq 8$, see \cite{Chen2};
	\end{itemize}
	
	\item The code $C_{(2,2^{m}-1,\delta,0)}$ has $d=\delta$ if $\delta=2l+2$, where $m \geq 6$ and $l \in \{1,2,3\}$, see \cite{Ding2022};
	
	\item The code $C_{(2,\frac{2^{m}-1}{\lambda},\delta,0)}$ has $d=\delta$ if
	\begin{itemize}
		\item $\delta=4$, where $m$ is sufficiently large, $\lambda<2^{\frac{m+2}{2}}$ and $\lambda \mid 2^m-1$, see \cite{Xie};
		
		\item  $\delta=8$, $\lambda=3$, where $m \geq 12$ and $m$ even, see \cite{Xie};
		
		\item $\delta=6$, where $m$ is sufficiently large, $2^{\frac{m-2}{2}} >\lambda$ and $\lambda \mid 2^m-1$, see \cite{H. Chen1}
	\end{itemize}
	
	\item The code $C_{(2,n,\delta,b)}$ satisfies $d=\delta$ under the following conditions:
	\begin{itemize}
		\item $n=(2^{2s}+1)(2^s-1)$, $\delta=3$ and $b=1$, where $s\geq 3$, see \cite{H. Chen};
		
		\item $n=(2^{2s}+1)(2^s-1)$, $\delta=5$ and $b=1$:
		\begin{itemize}
		\item $s$ is odd or $s\equiv 0 \pmod{4}$, see \cite{H. Chen};

		\item $s\geq 2$ (\cite{X. Wang});
		\end{itemize}
		
		\item $n=(2^{2s}+1)(2^s-1)$, $\delta=6$ and $b=0$, where $s \geq 8$, see \cite{H. Chen};
		
		\item $n=2^{2s}+2^s+1$, $\delta=3$ and $b=1$:
		\begin{itemize}
			\item $s$ is even, see \cite{H. Chen};
			
			\item $s\geq 2$, see \cite{X. Wang};
		\end{itemize}
		
		\item $n=2^{2s}+2^s+1$, $\delta=5$ and $b=1$, where $s \ge 3$ is an integer satisfying $s \equiv 2 \pmod{6}$, or $s \equiv 4 \pmod{6}$, or $5 \mid s$ and $15 \nmid s$, see \cite{X. Wang};

		\item $n=\frac{4^s-1}{3}$, $\delta=3$ and $b=1$, where $s \geq 4$, see \cite{H. Chen};
		
		\item $n=\frac{4^s-1}{3}$, $\delta=5$ and $b=1$:
		\begin{itemize}
			\item $s$ is even, see \cite{H. Chen};
			
			\item $s\geq 4$, see \cite{X. Wang};
		\end{itemize}
		
		\item $s(l,\lambda)=\max\{s_1(l, \lambda), s_2(l, \lambda)\}$, where $s_1(l, \lambda)$ is the smallest positive integer such that $1+l\lambda a(l, \lambda) < 2^{\left\lceil \frac{s_1(l,\lambda)}{2} \right\rceil}$, and $s_2(l, \lambda)$ is the smallest positive integer such that $(2l - 1)\lambda \leq 2^{\left\lceil \frac{s_2(l,\lambda)}{2} \right\rceil}$.
		Here $n=\frac{2^s-1}{\lambda}$, $\delta=2l$ and $b=0$, where $s \geq 3$, $s > s(l,\lambda)$, $\lambda < 2^{\lfloor \frac{s}{2}\rfloor}$ and $\lambda \mid 2^s-1$, see \cite[Page 20]{H. Chen};
		
	\end{itemize}
	
	\item The code $C_{(3,\frac{3^m-1}{2},\delta,1)}$ has $d=\delta$ in the following cases, see \cite{S. Li2017 1}:
	\begin{itemize}
		\item $\delta=3^{m-1}-\frac{3^{\lfloor\frac{m-1}{2}\rfloor}-1}{2}-1$, $m\geq 3$;
		\item $\delta=3^{m-1}-\frac{3^{\lfloor\frac{m+1}{2}\rfloor}-1}{2}-1$, $m\geq 3$;
	\end{itemize}
	
	\item The code $C_{(3,3^{m}-1,\delta,1)}$ has $d=\delta$ in the following cases, where $m\ge 3$, see \cite{Chen1}:
	\begin{itemize}
		\item $\delta=5$, if $2\mid m$ or $3\mid m$;
		\item $\delta=7$, if $3\mid m$ or $4\mid m$;
		\item $\delta=8$, if $3\mid m$.
	\end{itemize}
	
	\item The code $C_{(4,4^{m}-1,\delta,1)}$ has $d=\delta$ when $\delta\in\{5,6,7\}$, where $m\ge 3$ with $2\mid m$ or $3\mid m$, see \cite{Chen1};
	
	\item The code $C_{(p,p^p-1,\delta,1)}$ has $d=\delta$ when $\delta=2p+2$, where $p$ is an odd prime, see \cite{Chen2};
	
	\item The code $C_{(p,p^m-1,\delta,b)}$ has $d=\delta$ if
	\begin{itemize}
	
	\item $\delta=p$ and $b=0$, where $m>1$ and $p$ is an odd prime, see \cite{V. Tiwari2026};
	
	\item $\delta=(p-1)p^{m-1}-1-p^{\lfloor\frac{m-1}{2}\rfloor}$, $b=1$ and $m \geq2$, see \cite{Ding2017};
    \end{itemize}
	
	\item The code $C_{(q,\frac{q^m-1}{q-1},\delta,1)}$ has $d=\delta$ in the following cases, see \cite{S. Li2017 1}:
	\begin{itemize}
		\item $\delta=2$, $\gcd(m,q-1)>1$;
		
		\item \(\delta=3\), \(q\ge 3\) and one of the following conditions holds:
		\begin{itemize}
			\item \(q\equiv 1 \pmod 3\) and \(3\mid m\);
			\item \(q\equiv 2 \pmod 3\) and \(2\mid m\);
		\end{itemize}
		
		\item $\delta=\frac{q^i-1}{q-1}$, where $1 \leq i \leq m-1$ and $i \mid m$;
		
		\item $\delta=q^i+l$, where \(1\le i\le\left\lceil\frac{m}{2}\right\rceil-1,\ 1\le l\le q-1\) and $(q^i+l)\mid n$;
	\end{itemize}
	
	\item The code $C_{(q,\frac{q^m-1}{2},\delta,1)}$, $q$ odd,  has $d=\delta$ if
	\begin{itemize}
		\item $\delta=\frac{q^m-1-q^{m-1}-q^{\lfloor\frac{m-1}{2}\rfloor}}{2}$, where $q$ is an odd prime power and $m \geq 2$, see \cite{S. Zhu2019};
		
		\item $\delta=\frac{q^m-1-q^{m-1}-q^{\lfloor\frac{m+1}{2}\rfloor}}{2}$, where $q$ is an odd prime power and $m \geq 2$, see \cite{S. Zhu2019};
		
		\item $\delta=\frac{q^m-q^{m-1}}{2}-1-\frac{q^{\lfloor\frac{m-3}{2}\rfloor+i}-1}{2}$, where $1 \leq i \leq \left\lfloor\frac{m+11}{6}\right\rfloor$, $q$ is an odd prime power and $m \geq 2$, see \cite{X. Ling2020};
		\item $\delta=\frac{q^m-q^{m-1}-q^{\lfloor\frac{m-3}{2}\rfloor+i}-1}{2}$, where $q$ is an odd prime power, $m \geq 4$ and $1 \leq i \leq \left\lfloor\frac{m+6}{4}\right\rfloor$, see \cite{L. Wang}.
	\end{itemize}
	
	\item The code $C_{(q,\frac{q^{p}-1}{\lambda},\delta,1)}$ has $d=\delta$ if $\delta=p+1$, where $p$ is an odd prime, $q=p^{e}$ with $p\nmid e$ and $\lambda\mid q-1$, see \cite{Chen1};
	
	\item The code $C'_{(q,q^{m}-1,\delta',1)}$ with $\delta'=(\delta + 1)q^{m-h}-1$ and $2\le \delta\le h\le m$ has $d'=\delta'$ if a BCH code $C_{(q,q^{m}-1,\delta,1)}$ has $d=\delta$ and $p \mid (\delta+1)$, where $q$ is a power of a prime $p$, see \cite{W. W. Peterson};
	
	\item The code $C'_{(q,q^{m}-1,\delta,1)}$ has $d'=\delta$ if a BCH code $C_{(q,q^{h}-1,\delta,1)}$ has $d=\delta$ and $m \equiv 0 \pmod h$, see \cite{Chen1};
	
	\item The code $C_{(q,n,\delta,b)}$ has $d=\delta$ if
	\begin{itemize}
	\item $b=1$ and $\delta \mid n$, see \cite{A. Betten 2006};
	
	\item $\delta \mid \gcd(n,b-1)$, see \cite{S. Li 2017};
	
	\item $b=1$, $\gcd(n,q)=1$, $\gcd(n,q-1)=q-1$ and $\delta=k \delta_b$, where $\delta_b \mid \frac{n}{q-1}$ and $1 \leq k \leq q-1$, see \cite{H. Liu2017};
    \end{itemize}
	
	In particular, the code $C_{(q,q^m-1,\delta,1)}$ has $d=\delta$ if
	\begin{itemize}
	\item  $\delta=a \frac{q^m-1}{q-1}$, where $1 \leq a \leq q-1$, see \cite{Charpin1990, A. Cherchem2020};
	
	\item $\delta=k(q^h+1)$, $m=2h$ and $1 \leq k \leq q-1$, see \cite{H. Liu2017};
	
	\item
	 $\delta=k \frac{q^m-1}{q^2-1}$, where $m$ is an even integer and $1 \leq k \leq q-1$, see \cite{B. Pang};
	
	 \item $\delta=(at+1)\frac{q^m-1}{t(q-1)}$, where $m$ is an even integer, $1 \leq a \leq \left\lfloor\frac{q-2}{t}\right\rfloor$, $t>1$ and $t \mid (q+1)$, see \cite{B. Pang};
	\end{itemize}
	
	In particular, the code $C_{(q,\frac{q^m-1}{N},\delta,1)}$ has $d=\delta$ if $\delta=\frac{s(q^m-1)}{N(q-1)}$, where $1 \leq s \leq q-1$ and $N \mid \frac{q^m-1}{q-1}$ , see \cite{Miao};
	
	\item The code $C_{(q,q^m-1,\delta,b)}$ has $d=\delta$ if $\delta=k+2$ and $k+1 < q-1$, where $b,k \geq 0$, see \cite{V. Tiwari2026};
	
	\item The code $C_{(q,q^{m}-1,\delta,1)}$ with $\delta=q^{m}-q^{m-1}-q^{i}-1$ has $d=\delta$ if
	\begin{itemize}
	\item $\frac{m-2}{2}\le i\le m-\left\lfloor\frac{m}{3}\right\rfloor-1$, where $i$ is a nonnegative integer, see \cite{S. Li};
	
	\item $i=\frac{m-1}{2}$, $m$ is an odd integer with $m \geq 3$ and $q$ is an odd prime, see \cite{C. Li2019};
	
	\item $i=\frac{m}{2}-1$, $m$ is an even integer with $m \geq 4$ and $q$ is an odd prime, see \cite{C. Li2019};
	
	\item $i=\frac{m+1}{2}$, $m$ is an odd integer with $m \geq 5$ and $q$ is an odd prime, see \cite{C. Li2019};
	
	\item $i=\frac{m}{2}$, $m$ is an even integer with $m \geq 4$ and $q$ is an odd prime, see \cite{C. Li2019};
    \end{itemize}
	
	\item The code $C_{(q,q^{m}-1,\delta,1)}$ has $d=\delta$ if
	\begin{itemize}
	\item $\delta=a q^{m-1}-1$, where $1 \leq a \leq q-1$, see \cite{A. Cherchem2020};
		
	\item $\delta=q^{l}-1$ for $1\le l\le m-1$, see \cite[Page 260]{MScode} and \cite{W. W. Peterson, Ding2015};
	
	\item $\delta=\dfrac{q^m-1}{q^{m-t}-1}$, where \(t \equiv 0 \pmod{m-t}\), $m \geq 4$ and $m > t \geq 1$, see \cite{Ding1};
	
	\item $\delta=q^t+1$, where \(m \equiv 0 \pmod{2t}\) and $m \geq 4$, see \cite{Ding1};
	
	\item $\delta=(q-l_0)q^{m-l_1-1}-1$, where $0 \leq l_0 \leq q-2$ and $0 \leq l_1 \leq m-1$, see \cite{Ding2015};
	
	\item $\delta=(q-1)q^{m-1}-1-q^{\lfloor\frac{m+1}{2}\rfloor}$ and $m \geq 4$, see \cite{Ding2017};
	
	\item $2\le \delta \le q-1$, where $q$ is a prime power and $m \geq 1$, see \cite{Chen1};
	
	\item $\delta=q^{t}+1$ and $m \equiv 0 \pmod{pt}$, where $q$ is a power of a prime $p$, see \cite{Chen1};
	
	\item $\delta=r \frac{q^m-1}{q-1}+1$, where $r \mid (q-1)$ and $1 \leq r < q-1$, see \cite{Chen2};
	
	\item $\delta=q^t+1$, where $t \mid m$, $t < m$ and $q$ is a prime power, see \cite{Chen2};
	
	\item  $\delta=q+1$, where $m>1$, see \cite{V. Tiwari2026};
	
	\item $\delta=(1+v(tp^u-1))p^b-1 \geq 2$, $v \mid \frac{q^h-1}{q^s-1}$, where $q=p^e$, $s \mid h$, $h \mid m$, $1 \leq t \leq q$, $0 \leq u \leq es-\lceil \log_p t \rceil$ and $0 \leq b \leq e(m-h)$, see \cite{Zheng};
	
	\item $\delta=[1+v((q^t+2)p^u-1)]p^b-1 \geq 2$, $v \mid \frac{q^h-1}{q^s-1}$, where $q=p^e$, $l \mid s$, $s \mid h$, $h \mid m$, $t \mid l$, $1 \leq t < l$, $0 \leq u \leq e(s-l)$ and $0 \leq b \leq e(m-h)$, see \cite{Zheng};
	
	\item $\delta=k \frac{p^a-1}{p^g-1}+1 \geq 2$, where $q=p^e$, $a \mid em$, $g=\gcd(a,e)$ and $1 \leq k \leq p^g-2$, see \cite{Zheng};
	
	\item $\delta=q^{2r}+1$, where $q=p^e$ and $5r \mid m$, see \cite{Zheng};
	
	\item $\delta=q^{3r}+1$, where $q=p^e$ and $8r \mid m$, see \cite{Zheng};
    \end{itemize}

    \item For $n=q+1$, the code $\mathbf C_{(q,n,3,h)}$ has minimum
    distance $3$ if and only if $\gcd(2h+1,q+1)\ne1$, see \cite{Xu2025};
    	
    \item For $n=q^m+1$, the code $\mathbf C_{(q,n,3,h)}$ has minimum distance $3$ if and only if $\gcd(2h+1,q+1,q^m+1)\ne1$, see \cite{Xu2026}.
\end{enumerate}

On the other hand, it is well-known that the true minimum distance of a primitive narrow-sense BCH code with designed distance $\delta$ is at most $q\delta-1$, see \cite[Theorem 6, page 261]{MScode}. It is well-known that some BCH codes have their true minimum distance strictly larger than their Bose distances, see \cite{Charpin,Zheng1,Zheng2}.\\

\subsection{Contributions}

{\bf Theorem 1.1.} {\em Let $g(x) \in {\F}_p[x]$ be an irreducible polynomial of the form $$g(x)=\sum_{i=1}^t a_i x^{pi}+\lambda x+1,$$  $a_i \in {\F}_p$, $\lambda \in {\F}_p$ is nonzero, with the degree $\deg g(x)=r$. Let $h \geq 1$ be a positive integer. Then the $p$-ary BCH code ${\bf C}_{(p, p^{hr}-1, r,0)}$ has its minimum distance equal to $r$.}\\

Following the idea of \cite{Chen1,Chen2}, ${\F}_q$-good zero-sets were introduced in \cite{Zheng} to determine true minimum distances of BCH codes. Let ${\F}_{q^m}$ be an extension field of ${\F}_q$. A subset $A \subseteq {\F}_{q^m}$ is called an ${\F}_q$-good zero-set, if $0 \in A$ and there exists a nonzero $\lambda \in {\F}_{q^m}$ such that $P'(a) \in \lambda {\F}_q$ for $a \in A$, where $P(x)=\prod_{a \in A} (x-a)$, and $P'(x)$ is its derivative. It was proved in \cite[Theorem 1]{Zheng} that the true minimum distance of the primitive narrow-sense BCH code with designed distance $\delta$ is $\delta$, if there is an ${\F}_q$-good zero-set with the cardinality $|A|=\delta+1$.\\

If the set $A \subseteq {\F}_{q^m}$ is not required to contain the zero element, we call this set the second class ${\F}_q$-good zero-set. A subset $A \subseteq {\F}_{q^m}$ is called a second class ${\F}_q$-good zero-set, if there exists a nonzero $\lambda \in {\F}_{q^m}$ such that $P'(a) \in \lambda {\F}_q$, for $a \in A$, where $P(x)=\prod_{a \in A} (x-a)$, and $P'(x)$ is its derivative. It follows from Lemma 2.1 below that the BCH code ${\bf C}_{(q, q^m-1, r, 0)}$ has the true minimum distance $r$ if and only if there exists a second class ${\F}_q$-good zero-set of cardinality $r$ in ${\F}_{q^m}$.\\

To study BCH codes ${\bf C}_{(q, q^m-1, r, b)}$ with arbitrary offset $b$, we introduce the following notion of a \(b\)-good zero-set.\\

{\bf Definition 1.1}
	Let $b\in\mathbb Z$ denote the starting exponent in the BCH code notation $\mathbf{C}_{(q,n,\delta,b)}$. A nonempty set $A\subseteq\mathbb F_{q^m}$, with $0\notin A$ if $b\ne0$, is called a \emph{$b$-good zero-set over $\mathbb F_q$} if there exists $\lambda\in\mathbb F_{q^m}^{*}$ such that
	\begin{equation}\label{eq:b-good-zero-set}
		\left.x^bP_A'(x)\right|_{x=a}\in\lambda\mathbb F_q^{*},\qquad a\in A,
	\end{equation}
	where $P_A(x)=\prod_{a\in A}(x-a)$ and $P_A'(x)$ is its formal derivative.\\

The case $b=0$ recovers the second class $\mathbb F_q$-good zero-sets. For $b=1$, condition~\eqref{eq:b-good-zero-set} is equivalent to $A\cup\{0\}$ being an $\mathbb F_q$-good zero-set in the sense of Zheng~[45].\\


Let $\beta\in{\mathbb F}_{q^m}^{*}$ be an element of order $\frac{q^m-1}{\lambda}$, where $\lambda$ is a positive divisor of $q^m-1$. Then $\beta$ generates a multiplicative subgroup $G$ of ${\mathbb F}_{q^m}^{*}$ of order $\frac{q^m-1}{\lambda}$. For $b\in\mathbb Z$ and $2\le r\le\frac{q^m-1}{\lambda}$, it follows from Lemma 2.1 below that the BCH code ${\bf C}_{(q,\frac{q^m-1}{\lambda},r,b)}$ defined with respect to $\beta$ has minimum distance $r$ if and only if there exists a $b$-good zero-set $A\subseteq G$ over ${\F}_q$ of cardinality $r$. In particular, the BCH code ${\bf C}_{(q,\frac{q^m-1}{\lambda},r,1)}$ has minimum distance $r$ if and only if there exists a $0$-good zero-set $A$ of cardinality $r+1$ such that $0 \in A$ and $A\setminus \{0\} \subseteq G$.\\


{\bf Theorem 1.2.} {\em Let $t\ge1$ be an integer, let $G$ be a multiplicative subgroup of ${\F}_{q^m}^{*}$, and put $e=\frac{q^{mt}-1}{q^m-1}$. Let $Tr,N:{\F}_{q^{mt}}\longrightarrow{\F}_{q^m}$ be the trace and norm maps, respectively, with $N(0)=0$. Then the following hold.\\
	
	a) If $A\subseteq{\F}_{q^m}$ is a $0$-good zero-set over ${\F}_q$, then $Tr^{-1}(A)$ is also a $0$-good zero-set over ${\F}_q$, of cardinality $|A|q^{m(t-1)}$.\\
	
	b) Let $b\in\mathbb Z$. Set $e=1+q^m+\cdots+q^{m(t-1)}=\frac{q^{mt}-1}{q^m-1}$. If $A\subseteq G$ is a $b$-good zero-set over ${\F}_q$, then $N^{-1}(A)\subseteq N^{-1}(G)$ is an $(e(b-1)+1)$-good zero-set over ${\F}_q$, of cardinality $e|A|$.\\}

Based on these two general results, infinitely many new families of BCH codes attaining their designed minimum distances are presented in this paper.\\

The paper is organized as follows. In Section 2, we prove our main results Theorems 1.1 and 1.2. We give some irreducible polynomials over binary, ternary and pentanary fields in Section 3. In Section 4, infinitely many new infinite families of $q$-ary BCH codes attaining their designed distances are given. Section 5 concludes the paper. \\

\section{Main results}

We first recall the following result in \cite{Chen3}.\\

{\bf Lemma 2.1.} {\em 1) Let $\alpha_1, \ldots, \alpha_{r+1} \in {\F}_{q^m}$ be $r+1$ distinct elements, and  $F(x)=\prod_{i=1}^{r+1}(x-\alpha_i)$. Let $V$ be the $r \times (r+1)$ Vandermonde matrix of the following form:

$$
\left(
\begin{array}{cccccccc}
1&1&1&\cdots&1\\
\alpha_1&\alpha_2&\alpha_3&\cdots&\alpha_{r+1}\\
\alpha_1^2&\alpha_2^2&\alpha_3^2&\cdots&\alpha_{r+1}^2\\
\cdots&\cdots&\cdots&\cdots&\cdots\\
\alpha_1^{r-1}&\alpha_2^{r-1}&\alpha_3^{r-1}&\cdots&\alpha_{r+1}^{r-1}\\
\end{array}
\right)
$$

Then the rank of $V$ is $r$, and the one-dimensional solution space of $V \cdot {\bf x}={\bf 0}$ is spanned by $${\bf x}=(\frac{1}{F'(\alpha_1)},\ldots,\frac{1}{F'(\alpha_{r+1})})^{\tau}.$$

2) Let \(\alpha_1,\ldots,\alpha_{r+1}\) be distinct nonzero elements of \(\mathbb F_{q^m}\). Let $V_1$ be the following $r \times (r+1)$ matrix

$$
\left(
\begin{array}{cccccccc}
\alpha_1&\alpha_2&\alpha_3&\cdots&\alpha_{r+1}\\
\alpha_1^2&\alpha_2^2&\alpha_3^2&\cdots&\alpha_{r+1}^2\\
\cdots&\cdots&\cdots&\cdots&\cdots\\
\alpha_1^{r-1}&\alpha_2^{r-1}&\alpha_3^{r-1}&\cdots&\alpha_{r+1}^{r-1}\\
\alpha_1^{r}&\alpha_2^{r}&\alpha_3^{r}&\cdots&\alpha_{r+1}^{r}\\
\end{array}
\right)
$$
Then the solution space of $V_1 \cdot {\bf x}={\bf 0}$ is spanned by $(\frac{1}{\alpha_1F'(\alpha_1)},\ldots,\frac{1}{\alpha_{r+1}F'(\alpha_{r+1})})^{\tau}$.}\\

{\bf Proof.} See the proof of \cite[Theorem 1]{Chen3}.\\

More generally, let $b\in\mathbb Z$ and suppose that
$\alpha_1,\ldots,\alpha_{r+1}$ are distinct and nonzero. Let $V_b=(\alpha_j^{b+i})_{0\le i\le r-1,\,1\le j\le r+1}$. Since $V_b=V\operatorname{diag}(\alpha_1^b,\ldots,\alpha_{r+1}^b)$, Lemma 2.1(1) shows that the nullspace of $V_b$ is spanned by
$(\frac{1}{\alpha_1^bF'(\alpha_1)},\ldots,
\frac{1}{\alpha_{r+1}^bF'(\alpha_{r+1})})^{\tau}$.\\

It is obvious that the parity-check matrix of the BCH code ${\bf C}_{(q,q^m-1, r, 0)}$ is of the following form:

$$
\left(
\begin{array}{cccccccc}
1&1&1&\cdots&1\\
\alpha_1&\alpha_2&\alpha_3&\cdots&\alpha_{q^m-1}\\
\alpha_1^2&\alpha_2^2&\alpha_3^2&\cdots&\alpha_{q^m-1}^2\\
\cdots&\cdots&\cdots&\cdots&\cdots\\
\alpha_1^{r-2}&\alpha_2^{r-2}&\alpha_3^{r-2}&\cdots&\alpha_{q^m-1}^{r-2}\\
\end{array}
\right)
$$

Then it follows from Lemma 2.1 that the true minimum distance of ${\bf C}_{(q,q^m-1,r,0)}$ is $r$ if and only if there exists a second class ${\F}_q$-good zero-set of the cardinality $r$ in the extension field ${\F}_{q^m}$.\\

{\bf Theorem 2.1.} {\em Let $g(x) \in {\F}_p[x]$ be an irreducible polynomial of the form $$g(x)=\sum_{i=1}^t a_i x^{pi}+\lambda x+1,$$  $a_i \in {\F}_p$, $\lambda \in {\F}_p$ is nonzero, with the degree $\deg g(x)=r$. Let $h \geq 1$ be a positive integer. Then the $p$-ary BCH code ${\bf C}_{(p, p^{hr}-1, r,0)}$ has its minimum distance equal to $r$.}\\

{\bf Proof.} Notice that ${\F}_p[x]/(g(x))$ is the finite field ${\F}_{p^r}$, since $g(x)$ is irreducible. Then all $r$ distinct roots of the equation $g(x)=0$ are in the extension field ${\F}_{p^{rh}}$. Notice that $g'(x)=\lambda$. The set of all roots of $g(x)$ is a second class ${\F}_p$-good zero-set in ${\F}_{p^{rh}}$. The conclusion follows.\\


%

{\bf Theorem 2.2.} {\em Let $t\ge1$ be an integer, let $G$ be a multiplicative subgroup of ${\F}_{q^m}^{*}$, and put $e=\frac{q^{mt}-1}{q^m-1}$. Let $Tr,N:{\F}_{q^{mt}}\longrightarrow{\F}_{q^m}$ be the trace and norm maps, respectively, with $N(0)=0$. Then the following hold.\\
	
	a) If $A\subseteq{\F}_{q^m}$ is a $0$-good zero-set over ${\F}_q$, then $Tr^{-1}(A)$ is also a $0$-good zero-set over ${\F}_q$, of cardinality $|A|q^{m(t-1)}$.\\
	
	b) Let $b\in\mathbb Z$. Set $e=1+q^m+\cdots+q^{m(t-1)}=\frac{q^{mt}-1}{q^m-1}$. If $A\subseteq G$ is a $b$-good zero-set over ${\F}_q$, then $N^{-1}(A)\subseteq N^{-1}(G)$ is an $(e(b-1)+1)$-good zero-set over ${\F}_q$, of cardinality $e|A|$.\\}

{\bf Proof.} Let $P_A(x)=\prod_{a\in A}(x-a)$. Since $e=1+q^m+\cdots+q^{m(t-1)}$, we have $e=1$ in ${\F}_q$.
For a), $P_{Tr^{-1}(A)}(x)=P_A(Tr(x))$ and $Tr'(x)=1$, so $P_{Tr^{-1}(A)}'(x)=P_A'(Tr(x))$.\\

For b), $P_{N^{-1}(A)}(x)=P_A(x^e)$, and $x^{e(b-1)+1}P_{N^{-1}(A)}'(x)=N(x)^bP_A'(N(x))$ for $x\in N^{-1}(A)$.\\

\section{Some low-weight irreducible polynomials in ${\F}_p[x]$, $p=2,3,5$}
Low weight binary irreducible polynomials have important applications in the low bit complexity hardware architecture of finite fields, which is key for coding and cryptography. In this paper and \cite{Chen1}, we give their applications in determining true minimum distances of binary BCH codes. It is a long-standing conjecture that for each degree $n$, there exists an irreducible pentanomial of the form $x^n+x^{j_3}+x^{j_2}+x^{j_1}+1$, $j_3>j_2>j_1$, see \cite{Seroussi}.\\

In this section, we employ Magma to search for irreducible trinomials and pentanomials over \(\mathbb{F}_2\) of the form
$$x^{2r}+x+1 \quad \text{and} \quad x^{2r_1}+x^{2r_2}+x^{2r_3}+x+1,$$
where $243663 \geq r$ and \(50 \geq r_1>r_2>r_3\). The obtained results are listed in Table \ref{table1} and Table \ref{table2}, respectively. For Table \ref{table2}, only one representative pentanomial is recorded for each listed $r_1$ for brevity.

\begin{longtable}{|l|l|l|}
	\caption {Irreducible trinomials $x^{2r}+x+1 \in \F_2[x]$}
	\label{table1}
	\\ \hline
	No. & $r$ & $x^{2r}+x+1$\\ \hline
	$1$ & $1$ & $x^{2}+x+1$\\ \hline
	$2$ & $2$ & $x^{4}+x+1$\\ \hline
	$3$ & $3$ & $x^{6}+x+1$\\ \hline
	$4$ & $11$ & $x^{22}+x+1$\\ \hline
	$5$ & $14$ & $x^{28}+x+1$\\ \hline
	$6$ & $15$ & $x^{30}+x+1$\\ \hline
	$7$ & $23$ & $x^{46}+x+1$\\ \hline
	$8$ & $30$ & $x^{60}+x+1$\\ \hline
	$9$ & $86$ & $x^{172}+x+1$\\ \hline
	$10$ & $266$ & $x^{532}+x+1$\\ \hline
	$11$ & $450$ & $x^{900}+x+1$\\ \hline
	$12$ & $683$ & $x^{1366}+x+1$\\ \hline
	$13$ & $1190$ & $x^{2380}+x+1$\\ \hline
	$14$ & $1655$ & $x^{3310}+x+1$\\ \hline
	$15$ & $5099$ & $x^{10198}+x+1$\\ \hline
	$16$ & $10923$ & $x^{21846}+x+1$\\ \hline
	$17$ & $13643$ & $x^{27286}+x+1$\\ \hline
	$18$ & $26742$ & $x^{53484}+x+1$\\ \hline
	$19$ & $41703$ & $x^{83406}+x+1$\\ \hline
	$20$ & $43691$ & $x^{87382}+x+1$\\ \hline
	$21$ & $51734$ & $x^{103468}+x+1$\\ \hline
	$22$ & $99479$ & $x^{198958}+x+1$\\ \hline
	$23$ & $165543$ & $x^{331086}+x+1$\\ \hline
	$24$ & $243663$ & $x^{487326}+x+1$\\ \hline
\end{longtable}

\begin{longtable}{|l|l|l|}
	\caption{Irreducible pentanomials $x^{2r_1}+x^{2r_2}+x^{2r_3}+x+1 \in \mathbb{F}_2[x]$. One representative is given for each listed $r_1$.}
	\label{table2}
	\\
	\hline
	No. & $(r_1, r_2, r_3)$ & $x^{2r_1}+x^{2r_2}+x^{2r_3}+x+1$ \\ \hline
	1 & $(3,2,1)$ & $x^6 + x^4 + x^2 + x + 1$ \\ \hline
	2 & $(5,3,1)$ & $x^{10} + x^6 + x^2 + x + 1$ \\ \hline
	3 & $(6,2,1)$ & $x^{12} + x^4 + x^2 + x + 1$ \\ \hline
	4 & $(7,3,2)$ & $x^{14} + x^6 + x^4 + x + 1$ \\ \hline
	5 & $(8,3,1)$ & $x^{16} + x^6 + x^2 + x + 1$ \\ \hline
	6 & $(9,4,1)$ & $x^{18} + x^8 + x^2 + x + 1$ \\ \hline
	7 & $(10,2,1)$ & $x^{20} + x^4 + x^2 + x + 1$ \\ \hline
	8 & $(11,4,1)$ & $x^{22} + x^8 + x^2 + x + 1$ \\ \hline
	9 & $(12,5,3)$ & $x^{24} + x^{10} + x^6 + x + 1$ \\ \hline
	10 & $(13,3,1)$ & $x^{26} + x^6 + x^2 + x + 1$ \\ \hline
	11 & $(14,3,2)$ & $x^{28} + x^6 + x^4 + x + 1$ \\ \hline
	12 & $(15,3,2)$ & $x^{30} + x^6 + x^4 + x + 1$ \\ \hline
	13 & $(16,7,3)$ & $x^{32} + x^{14} + x^6 + x + 1$ \\ \hline
	14 & $(17,3,1)$ & $x^{34} + x^6 + x^2 + x + 1$ \\ \hline
	15 & $(18,5,3)$ & $x^{36} + x^{10} + x^6 + x + 1$ \\ \hline
	16 & $(19,4,3)$ & $x^{38} + x^8 + x^6 + x + 1$ \\ \hline
	17 & $(20,7,4)$ & $x^{40} + x^{14} + x^8 + x + 1$ \\ \hline
	18 & $(21,8,1)$ & $x^{42} + x^{16} + x^2 + x + 1$ \\ \hline
	19 & $(22,6,2)$ & $x^{44} + x^{12} + x^4 + x + 1$ \\ \hline
	20 & $(23,5,3)$ & $x^{46} + x^{10} + x^6 + x + 1$ \\ \hline
	21 & $(24,17,15)$ & $x^{48} + x^{34} + x^{30} + x + 1$ \\ \hline
	22 & $(25,8,1)$ & $x^{50} + x^{16} + x^2 + x + 1$ \\ \hline
	23 & $(26,6,1)$ & $x^{52} + x^{12} + x^2 + x + 1$ \\ \hline
	24 & $(27,5,4)$ & $x^{54} + x^{10} + x^8 + x + 1$ \\ \hline
	25 & $(28,11,7)$ & $x^{56} + x^{22} + x^{14} + x + 1$ \\ \hline
	26 & $(29,4,1)$ & $x^{58} + x^8 + x^2 + x + 1$ \\ \hline
	27 & $(30,5,1)$ & $x^{60} + x^{10} + x^2 + x + 1$ \\ \hline
	28 & $(31,7,5)$ & $x^{62} + x^{14} + x^{10} + x + 1$ \\ \hline
	29 & $(32,15,9)$ & $x^{64} + x^{30} + x^{18} + x + 1$ \\ \hline
	30 & $(33,2,1)$ & $x^{66} + x^4 + x^2 + x + 1$ \\ \hline
	31 & $(34,5,1)$ & $x^{68} + x^{10} + x^2 + x + 1$ \\ \hline
	32 & $(35,5,3)$ & $x^{70} + x^{10} + x^6 + x + 1$ \\ \hline
	33 & $(36,29,9)$ & $x^{72} + x^{58} + x^{18} + x + 1$ \\ \hline
	34 & $(37,3,1)$ & $x^{74} + x^6 + x^2 + x + 1$ \\ \hline
	35 & $(38,3,2)$ & $x^{76} + x^6 + x^4 + x + 1$ \\ \hline
	36 & $(39,6,3)$ & $x^{78} + x^{12} + x^6 + x + 1$ \\ \hline
	37 & $(40,24,19)$ & $x^{80} + x^{48} + x^{38} + x + 1$ \\ \hline
	38 & $(41,9,1)$ & $x^{82} + x^{18} + x^2 + x + 1$ \\ \hline
	39 & $(42,7,1)$ & $x^{84} + x^{14} + x^2 + x + 1$ \\ \hline
	40 & $(43,5,3)$ & $x^{86} + x^{10} + x^6 + x + 1$ \\ \hline
	41 & $(44,15,2)$ & $x^{88} + x^{30} + x^4 + x + 1$ \\ \hline
	42 & $(45,13,1)$ & $x^{90} + x^{26} + x^2 + x + 1$ \\ \hline
	43 & $(46,8,1)$ & $x^{92} + x^{16} + x^2 + x + 1$ \\ \hline
	44 & $(47,4,3)$ & $x^{94} + x^8 + x^6 + x + 1$ \\ \hline
	45 & $(48,17,15)$ & $x^{96} + x^{34} + x^{30} + x + 1$ \\ \hline
	46 & $(49,15,1)$ & $x^{98} + x^{30} + x^2 + x + 1$ \\ \hline
	47 & $(50,7,1)$ & $x^{100} + x^{14} + x^2 + x + 1$ \\ \hline
\end{longtable}

Similarly, we search for irreducible quadrinomials and pentanomials over \(\mathbb{F}_3\) of the form
$$x^{3r_1}+x^{3r_2}+x+1 \quad \text{and} \quad x^{3r_1}+x^{3r_2}+x^{3r_3}+x+1,$$
with $100 \geq r_1>r_2>r_3$. These polynomials are listed in Table~\ref{table3} and Table~\ref{table4}, respectively. In Table~\ref{table3} and Table~\ref{table4}, one representative is given for each listed $r_1$ for which such an irreducible polynomial exists.

\begin{longtable}{|l|l|l|}
	\caption {Irreducible quadrinomials $x^{3r_1}+x^{3r_2}+x+1 \in \mathbb{F}_3[x]$. One representative is given for each listed $r_1$.}
	\label{table3}
	\\ \hline
	No. & $(r_1,r_2)$ & $x^{3r_1}+x^{3r_2}+x+1$\\ \hline
	1 & $(6,2)$ & $x^{18} + x^{6} + x + 1$ \\ \hline
	2 & $(7,1)$ & $x^{21} + x^{3} + x + 1$ \\ \hline
	3 & $(10,6)$ & $x^{30} + x^{18} + x + 1$ \\ \hline
	4 & $(14,2)$ & $x^{42} + x^{6} + x + 1$ \\ \hline
	5 & $(18,2)$ & $x^{54} + x^{6} + x + 1$ \\ \hline
	6 & $(22,12)$ & $x^{66} + x^{36} + x + 1$ \\ \hline
	7 & $(23,3)$ & $x^{69} + x^{9} + x + 1$ \\ \hline
	8 & $(26,22)$ & $x^{78} + x^{66} + x + 1$ \\ \hline
	9 & $(27,15)$ & $x^{81} + x^{45} + x + 1$ \\ \hline
	10 & $(30,26)$ & $x^{90} + x^{78} + x + 1$ \\ \hline
	11 & $(31,13)$ & $x^{93} + x^{39} + x + 1$ \\ \hline
	12 & $(35,33)$ & $x^{105} + x^{99} + x + 1$ \\ \hline
	13 & $(38,2)$ & $x^{114} + x^{6} + x + 1$ \\ \hline
	14 & $(39,5)$ & $x^{117} + x^{15} + x + 1$ \\ \hline
	15 & $(42,30)$ & $x^{126} + x^{90} + x + 1$ \\ \hline
	16 & $(46,28)$ & $x^{138} + x^{84} + x + 1$ \\ \hline
	17 & $(47,5)$ & $x^{141} + x^{15} + x + 1$ \\ \hline
	18 & $(50,18)$ & $x^{150} + x^{54} + x + 1$ \\ \hline
	19 & $(51,39)$ & $x^{153} + x^{117} + x + 1$ \\ \hline
	20 & $(54,2)$ & $x^{162} + x^{6} + x + 1$ \\ \hline
	21 & $(55,5)$ & $x^{165} + x^{15} + x + 1$ \\ \hline
	22 & $(58,2)$ & $x^{174} + x^{6} + x + 1$ \\ \hline
	23 & $(59,1)$ & $x^{177} + x^{3} + x + 1$ \\ \hline
	24 & $(62,52)$ & $x^{186} + x^{156} + x + 1$ \\ \hline
	25 & $(67,55)$ & $x^{201} + x^{165} + x + 1$ \\ \hline
	26 & $(70,2)$ & $x^{210} + x^{6} + x + 1$ \\ \hline
	27 & $(71,25)$ & $x^{213} + x^{75} + x + 1$ \\ \hline
	28 & $(74,4)$ & $x^{222} + x^{12} + x + 1$ \\ \hline
	29 & $(75,1)$ & $x^{225} + x^{3} + x + 1$ \\ \hline
	30 & $(79,73)$ & $x^{237} + x^{219} + x + 1$ \\ \hline
	31 & $(82,58)$ & $x^{246} + x^{174} + x + 1$ \\ \hline
	32 & $(87,75)$ & $x^{261} + x^{225} + x + 1$ \\ \hline
	33 & $(90,34)$ & $x^{270} + x^{102} + x + 1$ \\ \hline
	34 & $(91,81)$ & $x^{273} + x^{243} + x + 1$ \\ \hline
	35 & $(95,23)$ & $x^{285} + x^{69} + x + 1$ \\ \hline
	36 & $(99,57)$ & $x^{297} + x^{171} + x + 1$ \\ \hline
\end{longtable}

\begin{longtable}{|l|l|l|}
	\caption {Irreducible pentanomials $x^{3r_1}+x^{3r_2}+x^{3r_3}+x+1 \in \mathbb{F}_3[x]$. One representative is given for each listed $r_1$.}
	\label{table4}
	\\
	\hline
	No. & $(r_1, r_2, r_3)$ & $x^{3r_1}+x^{3r_2}+x^{3r_3}+x+1$ \\ \hline
	1 & $(3,2,1)$ & $x^{9} + x^{6} + x^{3} + x + 1$ \\ \hline
	2 & $(6,4,1)$ & $x^{18} + x^{12} + x^{3} + x + 1$ \\ \hline
	3 & $(7,4,1)$ & $x^{21} + x^{12} + x^{3} + x + 1$ \\ \hline
	4 & $(10,3,1)$ & $x^{30} + x^{9} + x^{3} + x + 1$ \\ \hline
	5 & $(11,4,1)$ & $x^{33} + x^{12} + x^{3} + x + 1$ \\ \hline
	6 & $(14,5,2)$ & $x^{42} + x^{15} + x^{6} + x + 1$ \\ \hline
	7 & $(15,4,1)$ & $x^{45} + x^{12} + x^{3} + x + 1$ \\ \hline
	8 & $(18,6,5)$ & $x^{54} + x^{18} + x^{15} + x + 1$ \\ \hline
	9 & $(19,6,1)$ & $x^{57} + x^{18} + x^{3} + x + 1$ \\ \hline
	10 & $(22,3,1)$ & $x^{66} + x^{9} + x^{3} + x + 1$ \\ \hline
	11 & $(23,4,2)$ & $x^{69} + x^{12} + x^{6} + x + 1$ \\ \hline
	12 & $(26,2,1)$ & $x^{78} + x^{6} + x^{3} + x + 1$ \\ \hline
	13 & $(27,6,1)$ & $x^{81} + x^{18} + x^{3} + x + 1$ \\ \hline
	14 & $(30,9,1)$ & $x^{90} + x^{27} + x^{3} + x + 1$ \\ \hline
	15 & $(31,6,2)$ & $x^{93} + x^{18} + x^{6} + x + 1$ \\ \hline
	16 & $(34,10,7)$ & $x^{102} + x^{30} + x^{21} + x + 1$ \\ \hline
	17 & $(35,5,2)$ & $x^{105} + x^{15} + x^{6} + x + 1$ \\ \hline
	18 & $(38,8,5)$ & $x^{114} + x^{24} + x^{15} + x + 1$ \\ \hline
	19 & $(39,6,2)$ & $x^{117} + x^{18} + x^{6} + x + 1$ \\ \hline
	20 & $(42,2,1)$ & $x^{126} + x^{6} + x^{3} + x + 1$ \\ \hline
	21 & $(43,10,8)$ & $x^{129} + x^{30} + x^{24} + x + 1$ \\ \hline
	22 & $(46,3,2)$ & $x^{138} + x^{9} + x^{6} + x + 1$ \\ \hline
	23 & $(47,11,8)$ & $x^{141} + x^{33} + x^{24} + x + 1$ \\ \hline
	24 & $(50,2,1)$ & $x^{150} + x^{6} + x^{3} + x + 1$ \\ \hline
	25 & $(51,4,2)$ & $x^{153} + x^{12} + x^{6} + x + 1$ \\ \hline
	26 & $(54,13,5)$ & $x^{162} + x^{39} + x^{15} + x + 1$ \\ \hline
	27 & $(55,9,8)$ & $x^{165} + x^{27} + x^{24} + x + 1$ \\ \hline
	28 & $(58,10,9)$ & $x^{174} + x^{30} + x^{27} + x + 1$ \\ \hline
	29 & $(59,8,3)$ & $x^{177} + x^{24} + x^{9} + x + 1$ \\ \hline
	30 & $(62,5,2)$ & $x^{186} + x^{15} + x^{6} + x + 1$ \\ \hline
	31 & $(63,12,3)$ & $x^{189} + x^{36} + x^{9} + x + 1$ \\ \hline
	32 & $(66,7,6)$ & $x^{198} + x^{21} + x^{18} + x + 1$ \\ \hline
	33 & $(67,5,4)$ & $x^{201} + x^{15} + x^{12} + x + 1$ \\ \hline
	34 & $(70,10,7)$ & $x^{210} + x^{30} + x^{21} + x + 1$ \\ \hline
	35 & $(71,10,5)$ & $x^{213} + x^{30} + x^{15} + x + 1$ \\ \hline
	36 & $(74,8,3)$ & $x^{222} + x^{24} + x^{9} + x + 1$ \\ \hline
	37 & $(75,5,2)$ & $x^{225} + x^{15} + x^{6} + x + 1$ \\ \hline
	38 & $(78,5,2)$ & $x^{234} + x^{15} + x^{6} + x + 1$ \\ \hline
	39 & $(79,16,7)$ & $x^{237} + x^{48} + x^{21} + x + 1$ \\ \hline
	40 & $(82,7,5)$ & $x^{246} + x^{21} + x^{15} + x + 1$ \\ \hline
	41 & $(83,8,2)$ & $x^{249} + x^{24} + x^{6} + x + 1$ \\ \hline
	42 & $(86,5,2)$ & $x^{258} + x^{15} + x^{6} + x + 1$ \\ \hline
	43 & $(87,12,2)$ & $x^{261} + x^{36} + x^{6} + x + 1$ \\ \hline
	44 & $(90,7,5)$ & $x^{270} + x^{21} + x^{15} + x + 1$ \\ \hline
	45 & $(91,2,1)$ & $x^{273} + x^{6} + x^{3} + x + 1$ \\ \hline
	46 & $(94,15,14)$ & $x^{282} + x^{45} + x^{42} + x + 1$ \\ \hline
	47 & $(95,12,10)$ & $x^{285} + x^{36} + x^{30} + x + 1$ \\ \hline
	48 & $(98,11,2)$ & $x^{294} + x^{33} + x^{6} + x + 1$ \\ \hline
	49 & $(99,5,4)$ & $x^{297} + x^{15} + x^{12} + x + 1$ \\ \hline
\end{longtable}

We further use Magma to find irreducible trinomials and quadrinomials over \(\mathbb{F}_5\) of the form
$$x^{5r}+x+1 \quad \text{and} \quad x^{5r_1}+x^{5r_2}+x+1,$$
where $6200 \geq r$ and \(100 \geq r_1>r_2\).
The results are summarized in Table \ref{table5} and Table \ref{table6}, respectively. For conciseness, Table \ref{table6} records only one representative quadrinomial for each listed \(r_1\).

\begin{longtable}{|l|l|l|}
	\caption {Irreducible trinomials $x^{5r}+x+1 \in \F_5[x]$}
	\label{table5}
	\\ \hline
	No. & $r$ & $x^{5r}+x+1$\\ \hline
	1 & $23$ & $x^{115}+x+1$\\ \hline
	2 & $1991$ & $x^{9955}+x+1$\\ \hline
	3 & $3279$ & $x^{16395}+x+1$\\ \hline
\end{longtable}

\begin{longtable}{|l|l|l|}
	\caption {Irreducible quadrinomials $x^{5r_1}+x^{5r_2}+x+1 \in \mathbb{F}_5[x]$. One representative is given for each listed $r_1$.}
	\label{table6}
	\\
	\hline
	No. & $(r_1, r_2)$ & $x^{5r_1}+x^{5r_2}+x+1$ \\ \hline
	1 & $(5,3)$ & $x^{25} + x^{15} + x + 1$ \\ \hline
	2 & $(19,15)$ & $x^{95} + x^{75} + x + 1$ \\ \hline
	3 & $(27,15)$ & $x^{135} + x^{75} + x + 1$ \\ \hline
	4 & $(29,23)$ & $x^{145} + x^{115} + x + 1$ \\ \hline
	5 & $(31,17)$ & $x^{155} + x^{85} + x + 1$ \\ \hline
	6 & $(33,3)$ & $x^{165} + x^{15} + x + 1$ \\ \hline
	7 & $(35,31)$ & $x^{175} + x^{155} + x + 1$ \\ \hline
	8 & $(39,17)$ & $x^{195} + x^{85} + x + 1$ \\ \hline
	9 & $(41,11)$ & $x^{205} + x^{55} + x + 1$ \\ \hline
	10 & $(45,27)$ & $x^{225} + x^{135} + x + 1$ \\ \hline
	11 & $(47,29)$ & $x^{235} + x^{145} + x + 1$ \\ \hline
	12 & $(49,47)$ & $x^{245} + x^{235} + x + 1$ \\ \hline
	13 & $(55,25)$ & $x^{275} + x^{125} + x + 1$ \\ \hline
	14 & $(59,13)$ & $x^{295} + x^{65} + x + 1$ \\ \hline
	15 & $(63,41)$ & $x^{315} + x^{205} + x + 1$ \\ \hline
	16 & $(65,23)$ & $x^{325} + x^{115} + x + 1$ \\ \hline
	17 & $(67,49)$ & $x^{335} + x^{245} + x + 1$ \\ \hline
	18 & $(71,9)$ & $x^{355} + x^{45} + x + 1$ \\ \hline
	19 & $(75,21)$ & $x^{375} + x^{105} + x + 1$ \\ \hline
	20 & $(77,3)$ & $x^{385} + x^{15} + x + 1$ \\ \hline
	21 & $(79,17)$ & $x^{395} + x^{85} + x + 1$ \\ \hline
	22 & $(83,25)$ & $x^{415} + x^{125} + x + 1$ \\ \hline
	23 & $(85,43)$ & $x^{425} + x^{215} + x + 1$ \\ \hline
	24 & $(91,79)$ & $x^{455} + x^{395} + x + 1$ \\ \hline
\end{longtable}

\section{New infinite families of BCH codes attaining their designed minimum distances}

From the irreducible polynomials in the previous section and Theorem 1.1, we have the following new infinite families of BCH codes attaining their designed distances.\\

{\bf Corollary 4.1.} {\em Suppose that $p \in \{2,3,5\}$ and $t$ is any given positive integer. Let $f(x) \in {\F}_p[x]$ be an irreducible polynomial as in Table 1-Table 6, with the degree $r$. Then the $p$-ary BCH code ${\bf C}_{(p,p^{rt}-1,r,0)}$ has its true minimum distance $r$.}\\

Combining Corollary 4.1 with Theorem 1.2, we have infinitely many new families of BCH codes attaining their designed distances.\\

{\bf Corollary 4.2.} {\em Let $p$ and $r$ be as in Corollary 4.1. Let $h_1=1,2,3,\ldots, $ and $h_2=2,3,4,\ldots,$ be two positive integers. Then the $p$-ary BCH code ${\bf C}_{(p,p^{rh_1h_2}-1,rp^{rh_1(h_2-1)},0)}$ has its true minimum distance $r\cdot p^{rh_1(h_2-1)}.$}\\

As listed in \cite{Seroussi}, the pentanomial $x^{542}+x^8+x^6+x+1$ is irreducible. From Theorems 1.1 and 1.2, we have the following result.\\

{\bf Corollary 4.3.} {\em 1) Let $h$ be any positive integer. The binary BCH code ${\bf C}_{(2,2^{542h}-1,542,0)}$ has its true minimum distance $542$.\\
2) Let $h_1$ and $h_2$ be two positive integers. The binary BCH code ${\bf C}_{(2,2^{542h_1h_2}-1,542 \cdot 2^{542h_1(h_2-1)},0)}$ has its true minimum distance $542 \cdot 2^{542h_1(h_2-1)}.$}\\

Notice that from Corollaries 4.1, 4.2 and 4.3, many new infinite families of binary, ternary and $5$-ary BCH codes with exact minimum distances are provided.\\

{\bf Lemma 4.1.} {\em Let $n \mid q^m-1$. Then there exists an ${\F}_q$-good zero-set of the cardinality $n+1$.}\\

{\bf Proof.} Let $U$ be the set of all $n$ roots of the equation $x^n-1=0$. ${\bf A}$ is the set of $n+1$ elements, consisting of $0$ and $n$ elements of $U$. Let $P(x)=x(x^n-1)$. It is clear that $P'(x)=(n+1)x^n-1$. Then $P'(0)=-1$ and $P'(u)=n$ for $u \in U$. This is an ${\F}_q$-good zero-set.\\

From Theorem 2.2, we have the following result.\\

{\bf Corollary 4.4.} {\em Let $n$ be a positive integer satisfying $n \mid q^m-1$. Assume that $2 \le (n+1)q^{m(t-1)}-1 < q^{mt}-1$. Then there is an ${\F}_q$-good zero-set in ${\F}_{q^{mt}}$ with the cardinality $(n+1)q^{m(t-1)}$. It follows that the primitive narrow-sense BCH code ${\bf C}_{(q,q^{mt}-1, (n+1)q^{m(t-1)}-1,1)}$ has its true minimum distance $(n+1)q^{m(t-1)}-1.$}\\

Notice that this case is not covered in \cite{Zheng}. By combining Theorem 1.2 and previous results in Subsection 1.3, infinitely many new families of BCH codes with their true minimum distances equal to their designed distances are presented as shown in the following two results.\\

{\bf Corollary 4.5.} {\em Let $p$  be a prime number and $e$ be a positive integer. Let $q=p^e$. Let $h$ be a positive integer satisfying $h \geq 2$. The primitive narrow-sense BCH code ${\bf C}_{(q,q^{mh}-1,\delta,1)}$ has minimum distance $\delta$ in each of the following cases, provided that $2\le \delta<q^{mh}-1$.\\
	
a) When $\delta=tp^uq^{m(h-1)}-1$, $1 \leq t \leq q$, $0 \leq u \leq em-\lceil \log_p t \rceil$;\\

b) When $\delta=tq^aq^{m(h-1)}-1$, $1 \leq t \leq q$, $0 \leq a \leq m-1$;\\

c) $\delta=(kv+1)q^{m(h-1)}-1$, $v \mid \frac{q^m-1}{q-1}$, $1\leq k \leq q-1$;\\

d) $\delta=(q^a+2)q^{m(h-1)}-1$, $2a \mid m$.}\\

{\bf Corollary 4.6.} {\em Let $q$ be a prime power and $h$ be a positive integer satisfying $h \geq 2$. The primitive narrow-sense BCH code ${\bf C}_{(q,q^{mh}-1,\delta,1)}$ has minimum distance $\delta$ in each of the following cases, provided that $2\le \delta<q^{mh}-1$.\\
	
a) $\delta=aq^{m-1}q^{m(h-1)}-1$, $1 \leq a \leq q-1$;\\

b) $\delta=q^lq^{m(h-1)}-1$, $1 \leq l \leq m-1$;\\

c) $\delta=(\frac{q^m-1}{q^{m-t}-1}+1)q^{m(h-1)}-1$, when $t \equiv 0 \pmod{m-t}$, $m \geq 4$ and $1 \leq t <m$;\\

d) $\delta=(q-l_0)q^{m-l_1-1}q^{m(h-1)}-1$, $0\leq l_0 \leq q-2$, $0 \leq l_1 \leq m-1$;\\

e) $\delta=((q-1)q^{m-1}-q^{\lfloor \frac{m+1}{2} \rfloor})q^{m(h-1)}-1$, $m \geq 4$.}\\


{\bf Corollary 4.7.} {\em Let $m \geq 12$ be an even positive integer and $h \geq 2$ be a positive integer. Then the binary BCH code ${\bf C}_{(2,\frac{2^{mh}-1}{3}, 8 \cdot \frac{2^{mh}-1}{2^m-1},\frac{2{mh}-1}{3}-\frac{2^{mh}-1}{2^m-1}+1)}$ has its minimum weight $8 \cdot \frac{2^{mh}-1}{2^m-1}$.}\\

{\bf Proof.} The conclusion follows from Theorem 2.2 b) and the previously known result 4 in Subsection 1.3.\\

{\bf Corollary 4.8.} {\em Let $q$ be an odd prime power and $m\geq 2$ be an integer. Let $h \geq 2$ be a positive integer. Then the BCH code ${\bf C}_{(q,\frac{q^{mh}-1}{2},\delta\cdot \frac{q^{mh}-1}{q^m-1},1)}$ has its true distance equal to $\delta \cdot \frac{q^{mh}-1}{q^m-1}$ in the following several cases.\\
	
	a) $\delta=\frac{q^m-1-q^{m-1}-q^{\lfloor\frac{m-1}{2}\rfloor}}{2}$;\\
	
	b) $\delta=\frac{q^m-1-q^{m-1}-q^{\lfloor\frac{m+1}{2}\rfloor}}{2}$;\\
	
	c) $\delta=\frac{q^m-q^{m-1}}{2}-1-\frac{q^{\lfloor\frac{m-3}{2}\rfloor+i}-1}{2}$, where $1 \leq i \leq \left\lfloor\frac{m+11}{6}\right\rfloor$;\\
	
	d) $\delta=\frac{q^m-q^{m-1}-q^{\lfloor\frac{m-3}{2}\rfloor+i}-1}{2}$, where $m \geq 4$ and $1 \leq i \leq \left\lfloor\frac{m+6}{4}\right\rfloor$.}\\

{\bf Proof.} The conclusion follows from Theorem 1.2 b) and 12 in Subsection 1.3.\\

The following lemma is useful to determine the exact minimum distances of primitive BCH codes of length $q^m-1$.\\

{\bf Lemma 4.2.} {\em Let $\lambda$ be a positive divisor of $q^m-1$ and put $n=\frac{q^m-1}{\lambda}$. Let $b$ be an integer.
		If the BCH code ${\bf C}_{(q,n,\delta,b)}$ has minimum distance
		$\delta$, then the primitive BCH code
		${\bf C}_{(q,q^m-1,\delta,b)}$ also has minimum distance $\delta$.}\\
	
	{\bf Proof.} Let $\alpha\in\F_{q^m}$ be a primitive $(q^m-1)$-th
	root of unity and set $\beta=\alpha^\lambda$. Then $\beta$ is a
	primitive $n$-th root of unity. Use $\beta$ and $\alpha$ to define
	the BCH codes of lengths $n$ and $q^m-1$, respectively.
	
	Let $c(x)=\sum_{i=0}^{n-1}c_i x^i$ represent a codeword of Hamming
	weight $\delta$ in ${\bf C}_{(q,n,\delta,b)}$. Define
	\[
	f(x)=c(x^\lambda)=\sum_{i=0}^{n-1}c_i x^{\lambda i}.
	\]
	Since $\lambda(n-1)<q^m-1$, the coefficient vector of $f(x)$,
	padded with zeros to length $q^m-1$, has Hamming weight $\delta$.
	For $j=0,\ldots,\delta-2$, we have
	\[
	f(\alpha^{b+j})
	=c\bigl((\alpha^{b+j})^\lambda\bigr)
	=c(\beta^{b+j})
	=0.
	\]
	Thus $f(x)$ represents a codeword of weight $\delta$ in
	${\bf C}_{(q,q^m-1,\delta,b)}$. Together with the BCH bound, this
	gives $d({\bf C}_{(q,q^m-1,\delta,b)})=\delta$.\\

Combining Theorem 1.2, Lemma 4.2 and 6 of Subsection 1.3, we have the following result.\\

{\bf Corollary 4.9.} {\em Let $h$ be a positive integer satisfying $h \geq 2$. The primitive narrow-sense ternary BCH code ${\bf C}_{(3, 3^{mh}-1, \delta, 1)}$ has its true minimum distance equal to $\delta$ in the following cases:\\
	
a) $\delta=(3^{m-1}-\frac{3^{\lfloor\frac{m-1}{2}\rfloor}-1}{2})3^{m(h-1)}-1$, $m \geq 3$;\\

b) $\delta=(3^{m-1}-\frac{3^{\lfloor\frac{m+1}{2}\rfloor}-1}{2})3^{m(h-1)}-1$, $m \geq 3$.}\\

Hence it is possible to combine Theorem 1.2, Lemma 4.2 and many known results in Subsection 1.3, to give new families of primitive BCH codes whose true minimum distances equal their designed distances. We list some of them in Tables 7-9.\\

\section{Conclusion}

In algebraic coding theory, it has been a long-standing problem to determine explicit minimum distances of BCH codes. In this paper, we give two general results to give new families of BCH codes with their exact minimum distances equal to their designed distances. Infinitely many new families of BCH codes with their true minimum distances equal to their designed distances are then presented in this paper. In Tables \ref{table7}-\ref{table9}, we list some primitive BCH codes attaining their designed minimum distances given in this paper.

\begin{longtable}{|l|c|l|}
	\caption{Primitive BCH codes
		$C_{(q,q^{mh}-1,\delta,0)}$ attaining their
		designed distances, where $h\geq 2$.}
	\label{table7}\\
	\hline
	BCH code &$\delta$
	& Conditions for $d(C_{(q,n,\delta,0)})=\delta$ \\ \hline
	
	$C_{(2,2^{mh}-1,\delta,0)}$ & $(2l+2)2^{m(h-1)}$&
	$m \geq 6$ and $l \in \{1,2,3\}$ \\
	\hline
	
	$C_{(2,2^{mh}-1,\delta,0)}$ & $4\cdot2^{m(h-1)}$ &$m$ is sufficiently large, $2^{\frac{m+2}{2}}>\lambda$ and $\lambda \mid 2^m-1$ \\\hline
	
	$C_{(2,2^{mh}-1,\delta,0)}$ & $8 \cdot2^{m(h-1)}$& $m \geq 12$ and $\lambda=3 \mid 2^m-1$ \\\hline
	
	$C_{(2,2^{mh}-1,\delta,0)}$ & $6 \cdot2^{m(h-1)}$& $m$ is sufficiently large, $2^{\frac{m-2}{2}} >\lambda$ and $\lambda \mid 2^m-1$\\ \hline
	
	$C_{(2,2^{mh}-1,\delta,0)}$ & $6 \cdot2^{m(h-1)}$& $(2^{2s}+1)(2^s-1) \mid 2^m-1$, where $s \geq 8$ \\ \hline
	
	$C_{(2,2^{mh}-1,\delta,0)}$ & \multirow{2}{*}{$2l \cdot2^{m(h-1)}$}& $n'=\frac{2^s-1}{\lambda} \mid 2^m-1$, where $s \geq 3$,\\ && $s > s(l,\lambda)$, $\lambda < 2^{\lfloor \frac{s}{2}\rfloor}$ and $\lambda \mid 2^s-1$\\ \hline
	
	$C_{(p,p^{mh}-1,\delta,0)}$
	& $p \cdot p^{m(h-1)}$& $m>1$ and $p$ is an odd prime  \\ \hline
	
	$C_{(q,q^{mh}-1,\delta,0)}$
	& $(k+2)q^{m(h-1)}$ & $q-1 >k+1$, where $k \geq 0$  \\ \hline
\end{longtable}

\begin{longtable}{|l|c|l|}
	\caption{Primitive narrow-sense BCH codes attaining their
		designed distances, where $h\geq 2$.}
	\label{table8}\\
	\hline
	BCH codes & $\delta$
	& Conditions for $d(C_{(q,n,\delta,1)})=\delta$ \\ \hline
	
	\multirow{17}{*}{$C_{(2,2^{mh}-1,\delta,1)}$}
	&$(a+1)\cdot 2^{m(h-1)}-1$&
	$n'=au \mid (2^m-1)$\\
	\cline{2-3}
	
	&$(2^{m-1}-2^{i})2^{m(h-1)}-1$ & $i\geq \frac{m}{2}-1$ \\
	\cline{2-3}
	
	&$(2^{m-1-s}-2^{m-1-s-i})2^{m(h-1)}-1$&
	$m-s-2 \geq i \geq1$ and $m-2i \geq s \geq 0$ \\ \cline{2-3}
	
	&$(2t+2)2^{m(h-1)}-1$&
	either $\sum_{i=0}^{t+1}\binom{2^{m}-1}{i}>2^{mt}$ or\\
	&& $m>\log_{2}((t+1)!)+1$ \\
	\cline{2-3}
	
	&$10\cdot 2^{m(h-1)}-1$&
	$8\mid m$ and $m\geq 8$ \\
	\cline{2-3}
	
	&$16\cdot 2^{m(h-1)}-1$&
	$14\mid m$ and $m\geq 8$ \\
	\cline{2-3}
	
	&\multirow{3}{*}{$4 \cdot 2^{m(h-1)}-1$}&
	$(2^{2s}+1)(2^s-1) \mid (2^m-1)$, where $s\geq 3$\\
	\cline{3-3}
	
	&&$(2^{2s}+2^s+1) \mid (2^m-1)$, $s$ is even or $s\geq 2$\\
	\cline{3-3}
	
	&&$\frac{4^s-1}{3} \mid (2^m-1)$, where $s \geq 4$\\
	\cline{2-3}
	
	&\multirow{7}{*}{$6 \cdot 2^{m(h-1)}-1$}&
	$(2^{2s}+1)(2^s-1) \mid (2^m-1)$, $s$ is odd\\
	&& or $s\equiv 0 \pmod{4}$\\
	\cline{3-3}
	
	&&$(2^{2s}+1)(2^s-1) \mid (2^m-1)$, where $s\geq 2$\\
	\cline{3-3}
	
	&&$(2^{2s}+2^s+1) \mid (2^m-1)$, where $s \ge 3$ is\\
	&& an integer satisfying $s \equiv 2 \pmod{6}$ or\\
	&& $s \equiv 4 \pmod{6}$, or $5 \mid s$ and $15 \nmid s$\\
	\cline{3-3}
	
	&&$\frac{4^s-1}{3} \mid (2^m-1)$, $s$ is even or $s\geq 4$\\
	\hline
	
	\multirow{5}{*}{$C_{(3,3^{mh}-1,\delta,1)}$}
	& $(3^{m-1}-\frac{3^{\lfloor\frac{m-1}{2}\rfloor}-1}{2})3^{m(h-1)}-1$& $m\geq 3$ \\
	\cline{2-3}
	
	& $(3^{m-1}-\frac{3^{\lfloor\frac{m+1}{2}\rfloor}-1}{2})3^{m(h-1)}-1$&  $m\geq 3$ \\
	\cline{2-3}
	
	&$6 \cdot3^{m(h-1)}-1$& \(m\geq3\) and either $2\mid m$ or $3\mid m$\\
	\cline{2-3}
	
	&$8 \cdot3^{m(h-1)}-1$& \(m\geq3\) and either $3\mid m$ or $4\mid m$\\
	\cline{2-3}
	
	& $9 \cdot3^{m(h-1)}-1$ & $3\mid m$\\ \hline
	
	$C_{(4,4^{mh}-1,\delta,1)}$
	&\multirow{2}{*}{$l \cdot 4^{m(h-1)}-1$}& $l \in\{6,7,8\}$,
	$m\ge 3$ with $2\mid m$\\
	& & or $3\mid m$ \\ \hline
	
	$C_{(p,p^{ph}-1,\delta,1)}$
	& $(2p+3) \cdot p^{p(h-1)}-1$& $p$ is an odd prime  \\ \hline
	
	$C_{(p,p^{mh}-1,\delta,1)}$
	& $((p-1)p^{m-1}-p^{\lfloor\frac{m-1}{2}\rfloor}) p^{m(h-1)}-1$ & $m \geq2$  \\ \hline
\end{longtable}

\begin{longtable}{|c|l|}
	\caption{Primitive narrow-sense BCH codes $C_{(q,q^{mh}-1,\delta,1)}$
		attaining their designed distances, where $h\geq 2$.}
	\label{table9}\\
	\hline
	$\delta$
	& Conditions for $d(C_{(q,n,\delta,1)})=\delta$ \\ \hline
	
	$3 \cdot q^{m(h-1)}-1$&
	$\gcd(m,q-1)>1$ \\ \hline
	
	\multirow{4}{*}{$4 \cdot q^{m(h-1)}-1$}&
	\(q\ge 3\), \(q\equiv 1 \pmod 3\) and  \(3\mid m\)\\
	\cline{2-2}
	
	&\(q\ge 3\), \(q\equiv 2 \pmod 3\) and \(2\mid m\) \\
	\cline{2-2}
	
	&$(q+1) \mid q^m-1$ and $\gcd(3,q+1) \neq 1$ \\
	\cline{2-2}
	
	&$(q^t+1) \mid q^m-1$ and $\gcd(3,q+1,q^t+1) \neq 1$ \\
	\hline

	$(\frac{q^i-1}{q-1}+1) \cdot q^{m(h-1)}-1$&
	$m-1 \geq i \geq 1$ and $i \mid m$ \\
	\hline
	
	$(q^i+l+1) \cdot q^{m(h-1)}-1$&
	$\left\lceil\frac{m}{2}\right\rceil-1 \geq i \geq 1$, $q-1 \geq l \geq 1$ and $(q^i+l)\mid \frac{q^m-1}{q-1}$ \\
	\hline
	
	$(\frac{q^m-1-q^{m-1}-q^{\lfloor\frac{m-1}{2}\rfloor}}{2}+1) \cdot q^{m(h-1)}-1$& $q$ is an odd prime power and $m \geq 2$\\
	\hline
	
	$(\frac{q^m-1-q^{m-1}-q^{\lfloor\frac{m+1}{2}\rfloor}}{2}+1) \cdot q^{m(h-1)}-1$& $q$ is an odd prime power and $m \geq 2$\\
	\hline
	
	\multirow{2}{*}{$(\frac{q^m-q^{m-1}-q^{\lfloor\frac{m-3}{2}\rfloor+i}+1}{2}) \cdot q^{m(h-1)}-1$}& $\left\lfloor\frac{m+11}{6}\right\rfloor \geq i \geq 1$, $q$ is an odd prime power, $m \geq 2$\\
	&  and $2 \mid (q^m-1)$\\
	\hline
	
	\multirow{2}{*}{$(\frac{q^m-q^{m-1}-q^{\lfloor\frac{m-3}{2}\rfloor+i}-1}{2}+1) \cdot q^{m(h-1)}-1$}& $q$ is an odd prime power, $m \geq 4$,\\
	& $\left\lfloor\frac{m+6}{4}\right\rfloor \geq i \geq 1$ and $2 \mid (q^m-1)$\\
	\hline
	
	$(l+1) \cdot q^{m(h-1)}-1$& $l \mid n'$ and $n' \mid (q^m-1)$\\
	\hline
	
	\multirow{2}{*}{$(k \delta_b+1) \cdot q^{m(h-1)}-1$}& $\gcd(n',q)=1$, $q-1 \mid n'$,$n' \mid (q^m-1)$,\\
	& $\delta_b \mid \frac{n'}{q-1}$ and $1 \leq k \leq q-1$\\
	\hline
	
	$(a \frac{q^m-1}{q-1}+1) \cdot q^{m(h-1)}-1$& $q-1 \geq a \geq 1$\\
	\hline
	
	$(k(q^{h'}+1)+1) \cdot q^{m(h-1)}-1$& $m=2h'$ and $q-1 \geq k \geq 1$\\
	\hline
	
	$(k \frac{q^m-1}{q^2-1}+1) \cdot q^{m(h-1)}-1$& $m$ is an even integer and $q-1\geq k \geq 1$\\
	\hline
	
	\multirow{2}{*}{$((at+1)\frac{q^m-1}{t(q-1)}+1) \cdot q^{m(h-1)}-1$}& $m$ is an even integer,
	$\left\lfloor\frac{q-2}{t}\right\rfloor \geq a \geq 1$, $t>1$\\
	& and $t \mid (q+1)$\\
	\hline
	
	$(\frac{s(q^m-1)}{N(q-1)}+1) \cdot q^{m(h-1)}-1$& $q-1 \geq s \geq 1$ and $N \mid \frac{q^m-1}{q-1}$\\
	\hline
	
	$(k+3) \cdot q^{m(h-1)}-1$& $q-1 > k+1 $, where $k \geq 0$\\
	\hline
	
	\multirow{10}{*}{$(q^{m}-q^{m-1}-q^{i}) \cdot q^{m(h-1)}-1$}
	& $m-\left\lfloor\frac{m}{3}\right\rfloor-1 \geq i \geq \frac{m-2}{2}$, where \\
	& $i$ is a nonnegative integer\\
	\cline{2-2}
	
	&$i=\frac{m-1}{2}$, $m$ is an odd integer with $m \geq 3$\\
	& and $q$ is an odd prime\\
	\cline{2-2}
	
	&$i=\frac{m}{2}-1$, $m$ is an even integer with $m \geq 4$\\
	& and $q$ is an odd prime\\
	\cline{2-2}
	
	&$i=\frac{m+1}{2}$, $m$ is an odd integer with $m \geq 5$\\
	& and $q$ is an odd prime\\
	\cline{2-2}
	
	&$i=\frac{m}{2}$, $m$ is an even integer with $m \geq 4$\\
	& and $q$ is an odd prime\\
	\hline
	
	$(a q^{m-1}) q^{m(h-1)}-1$& $q-1 \geq a \geq 1$\\
	\hline
	
	$q^{l} \cdot q^{m(h-1)}-1$& $m-1 \geq l \geq 1$\\
	\hline
	
	$(\dfrac{q^m-1}{q^{m-t}-1}+1) q^{m(h-1)}-1$& \(t \equiv 0 \pmod{m-t}\), $m \geq 4$ and $m > t \geq 1$ \\ \hline
	
	\multirow{2}{*}{$(p+2) q^{p(h-1)}-1$} & $m=p$,  $p$ is an odd prime, $q=p^{e}$ with\\
	& $p\nmid e$ and $\lambda\mid q-1$  \\ \hline
	
	\multirow{4}{*}{$(q^{t}+2) \cdot q^{m(h-1)}-1$}&
	\(m \equiv 0 \pmod{2t}\) and $m \geq 4$\\
	\cline{2-2}
	
	&$m \equiv 0 \pmod{pt}$, where $q$ is a\\
	& power of a prime $p$\\
	\cline{2-2}
	
	&$t \mid m$, $t < m$ and $q$ is a prime power\\
	\hline
	
	$(q-l_0)q^{m-l_1-1} q^{m(h-1)}-1$& $q-2 \geq l_0 \geq 0$ and $m-1 \geq l_1 \geq 0$\\
	\hline
	
	$((q-1)q^{m-1}-q^{\lfloor\frac{m+1}{2}\rfloor}) q^{m(h-1)}-1$& $m \geq 4$\\
	\hline
	
	$l \cdot q^{m(h-1)}-1$& $q \geq l \geq 3$, where $q$ is a prime power and $m \geq 1$\\
	\hline
	
	$(r \frac{q^m-1}{q-1}+2) q^{m(h-1)}-1$& $r \mid (q-1)$ and $q-1 > r \geq 1$\\
	\hline
	
	$(q+2) q^{m(h-1)}-1$& $m >1$\\
	\hline
	
	\multirow{3}{*}{$(1+v(tp^u-1))p^b \cdot q^{m(h-1)}-1$}& $(1+v(tp^u-1))p^b \geq 3$, $v \mid \frac{q^{h'}-1}{q^s-1}$, where $q=p^e$,\\
	& $s \mid h'$, $h' \mid m$, $1 \leq t \leq q$, $0 \leq u \leq es-\lceil \log_p t \rceil$\\
	& and $0 \leq b \leq e(m-h')$\\
	\hline
	
	\multirow{2}{*}{$[1+v((q^t+2)p^u-1)]p^b \cdot q^{m(h-1)}-1$}& $v \mid \frac{q^{h'}-1}{q^s-1}$, where $q=p^e$, $l \mid s$, $s \mid h'$, $h' \mid m$, $t \mid l$,\\
	&$1 \leq t < l$, $0 \leq u \leq e(s-l)$ and $0 \leq b \leq e(m-h')$\\
	\hline
	
	$(k \frac{p^a-1}{p^g-1}+2) \cdot q^{m(h-1)}-1$& $q=p^e$, $a \mid em$, $g=\gcd(a,e)$ and $1 \leq k \leq p^g-2$\\
	\hline
	
	$(q^{2r}+2) q^{m(h-1)}-1$& $q=p^e$ and $5r \mid m$\\
	\hline
	
	$(q^{3r}+2) q^{m(h-1)}-1$& $q=p^e$ and $8r \mid m$\\
	\hline
\end{longtable}

Throughout Tables~\ref{table7}--\ref{table9}, we restrict attention to parameters for which $2\le \delta<q^{mh}-1$.

\end{document}